\documentclass{aa}  

\usepackage{graphicx}
\usepackage{txfonts}    
\usepackage{subcaption}       
\usepackage{lscape}           
\usepackage{placeins}

\newcommand{\Teff}{\hbox{$T\sb{\rm eff}$}}          
\newcommand{\logg}{\hbox{$\log g$}}
\newcommand{\Msun}{\hbox{M$\sb{\odot}$}}

\begin{document}

\title{A possible explanation for the ultraviolet-optical abundance discrepancy
  in cool DQ white dwarfs}
\titlerunning{Ultraviolet-optical abundance discrepancy in cool DQ white dwarfs}

   \author{Detlev Koester\inst{1}
    \and Mairi W. O'Brien\inst{2}\email{mairi.obrien1@gmail.com}
    \and Pier-Emmanuel~Tremblay\inst{2}\email{P.Tremblay@warwick.ac.uk} 
    \and Boris~T.~G\"ansicke\inst{2}\email{boris.gaensicke@gmail.com}}     

   \institute{Institut für Theoretische Physik und Astrophysik,
     University of Kiel, 24098 Kiel, Germany
   \and Department of Physics, University of Warwick, Coventry CV4 7AL, UK }

   \date{}

   \abstract
   {Cool DQ white dwarfs are characterized by molecular
     lines of the Swan bands in the optical range. When ultraviolet
     (UV) spectra are available in the hotter objects, these show
     atomic lines of neutral carbon. Only a few analyses of such UV
     spectra have been performed, but the carbon abundances determined
     from the bands versus from the atomic lines disagree in all cases
     by large factors of up to ten or more.}
  {We tested an abundance stratification as a possible solution using
    four well-studied DQ in the 13\,pc sample of white dwarfs. }
  {We fit the energy distribution of the absolutely calibrated UV
    spectra and the Gaia parallax to determine \Teff\ and \logg. With
    these values, we determined (1) the carbon abundance from the Swan
    bands and (2) the carbon abundance from the atomic lines in the
    UV.}
  {After ruling out problems with atomic and molecular data, we found
    that the only plausible explanation is an
    inhomogeneous abundance structure of the carbon trace. The
    abundance in the radiative layer above the convection zone must be
    significantly lower than within the deeper convection zone.}
  {For a consistent description of the spectra throughout the whole
    wavelength range, the use of inhomogeneous abundance of carbon is
    necessary. The stratified layers must include the upper part of
    the convection zone, as predicted by the mixing-length
    approximation. It remains an open question whether this is
    physically possible (e.g., because the convection zone starts
    deeper by about 0.5 pressure scale heights in reality). As a side
    effect, the masses tend to be slightly higher than determined from
    homogeneous models.  If this scenario is confirmed, it may also
    show that the apparently lower average mass of the DQ compared to
    DB and DC is caused by incorrect assumptions in the model
    atmospheres and is not a real effect.}

   \maketitle
\nolinenumbers

\section{Introduction}
Cool (\Teff $<10\,000$\,K) or classic DQ white dwarfs are
characterized by molecular Swan bands of the C$_2$ molecules in the
optical range. The atmospheres are dominated by helium, with weak
traces of carbon
\citep{Koester.Weidemann.ea1982,Weidemann.Koester1995,
  Dufour.Bergeron.ea2005,Koester.Knist2006,Coutu.Dufour.ea2019,
  Koester.Kepler2019}.  The explanation is dredge-up of carbon when
the helium convection zone reaches into the tail of the carbon
distribution below the helium envelope
\citep{Koester.Weidemann.ea1982,Pelletier.Fontaine.ea1986}.  This
spectral class is distinguished from the warm or hot DQ
\citep{Dufour.Liebert.ea2007,Dufour.Fontaine.ea2008}, which are hotter
than 10\,000\,K, show atomic carbon lines, and typically have higher
masses ($>0.9$ M$_\odot$).  These objects, thought to originate from
the merger of two white dwarfs, are not considered in this study.

Since the effective temperatures of the DQ are low, they are rarely
observed in the UV region. However, when such spectra from
the International Ultraviolet Explorer (IUE) satellite, or more
recently, from the Cosmic Origins Spectrograph (COS) and the Space
Telescope Imaging Spectrograph (STIS) on board the Hubble Space
Telescope are studied \citep{OBrien.Tremblay.ea2026}, severe
discrepancies are found between results from the UV versus optical
region. The total energy distribution cannot be described by the
atmosphere models, and even more seriously, the carbon abundance from
the Swan bands is higher than the abundances from the UV atomic lines
by large factors. These discrepancies were described before in the
review by \cite{Dufour2011}, who mentioned unknown opacity sources,
atomic or molecular data, or line-broadening theories as possible
sources. The problem was also discussed by \cite{Coutu.Dufour.ea2019},
but no convincing solution has been proposed so far. The discrepancies
are called ``mysterious'' and are usually ignored.  They might,
however, indicate a serious flaw in our models or in our understanding
of the structure and evolution of DQ white dwarfs. We therefore
studied the problem in detail and tried to find an explanation.

\section{Data and atmospheric models}
We used as example the four DQ white dwarfs in the 13\,pc sample,
which show Swan bands and UV atomic lines: WD0208$-$510, WD0736$+$053
(Procyon\,B), WD1142$-$645, and WD2140$+$207.  Detailed descriptions
of the data and sources are given in \cite{OBrien.Tremblay.ea2026}.

The theoretical models were calculated with our code as originally
described in \cite{Koester2010}. Many improvements of the equation of
state and absorption processes were described in the recent
literature, e.g.
\cite{Koester.Gaensicke.ea2014}, \cite{Hollands.Koester.ea2017},
  \cite{Gaensicke.Koester.ea2018}, \cite{Hollands.Tremblay.ea2022}, and
  \cite{OBrien.Tremblay.ea2026}.

The most important \ion{C}{i} lines are the 2479.310, 1930.905, and
1657.008\,\AA\ (vacuum) lines.  The first line is assigned quality C+
in the National Institute of Standards (NIST) spectral line database,
and the others have quality A. The transition probabilities were
confirmed by \cite{Li.Amarsi.ea2021}. All three lines are often
asymmetric and cannot be well described with Voigt profiles. We
therefore used unified profiles, calculated with the theory developed
by \cite{Allard.Kielkopf1982} and \cite{Allard.Royer.ea1999}, but we
used our own code with improved numerical algorithms
\citep{Hollands.Koester.ea2017}. The adiabatic potential curves and
dipole moments were taken from \cite{Cargnoni2023}. These profiles are
very similar to those published recently by
\cite{Allard.Spiegelman2024}.

\begin{figure}[ht!]
  \centering
  \includegraphics[width=0.49\textwidth]{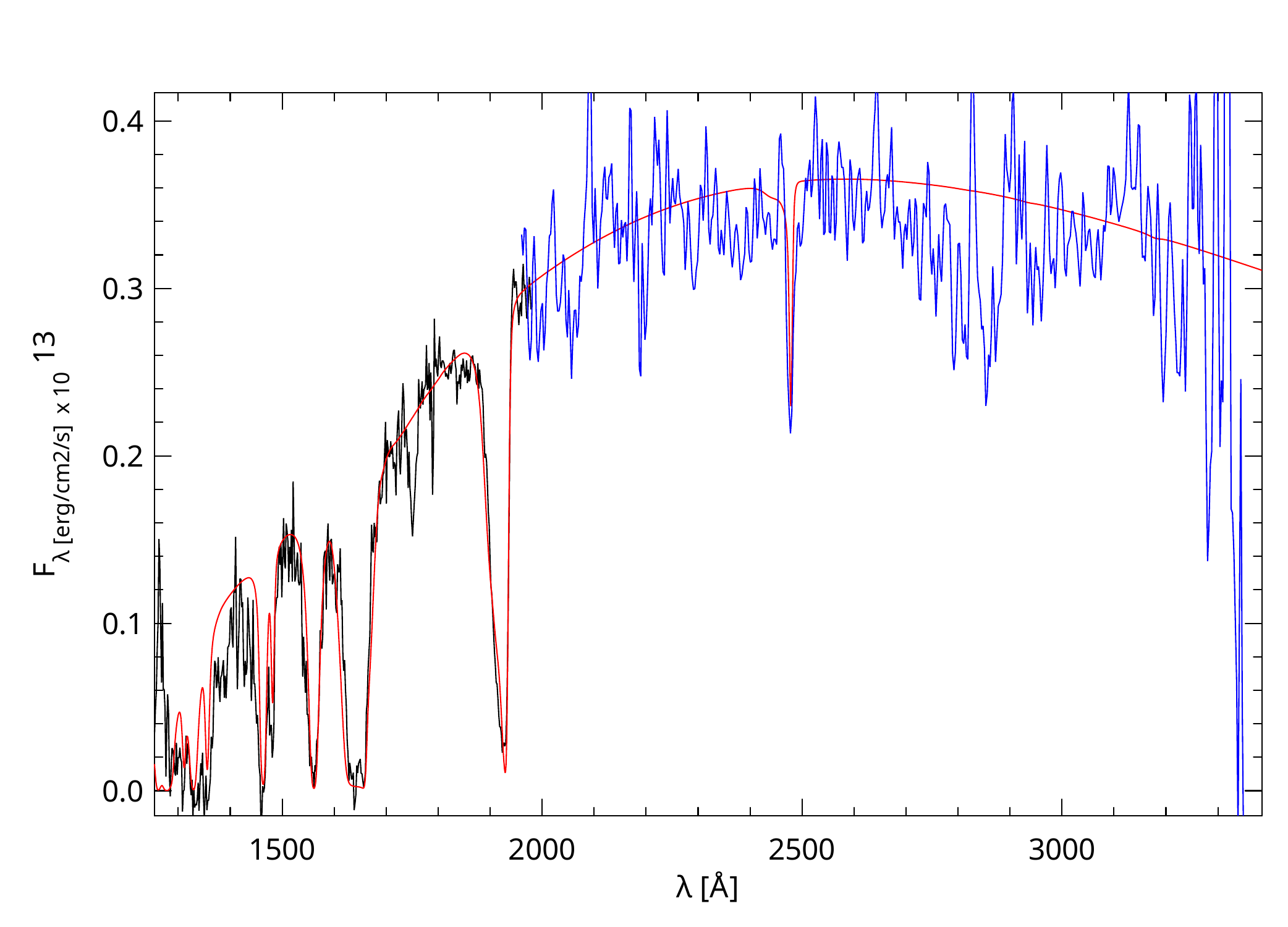}
  \caption{IUE spectrum of WD0806$-$661 (L97-3) and theoretical
    model with \Teff = 10\,000\,K, \logg = 8.0, and $\log$ N(C)/N(He) =
    [C/He] = $-$6.3.
  \label{Fig1_DQ}}
\end{figure}

\begin{figure*}[ht!]
  \centering
  \includegraphics[width=0.99\textwidth]{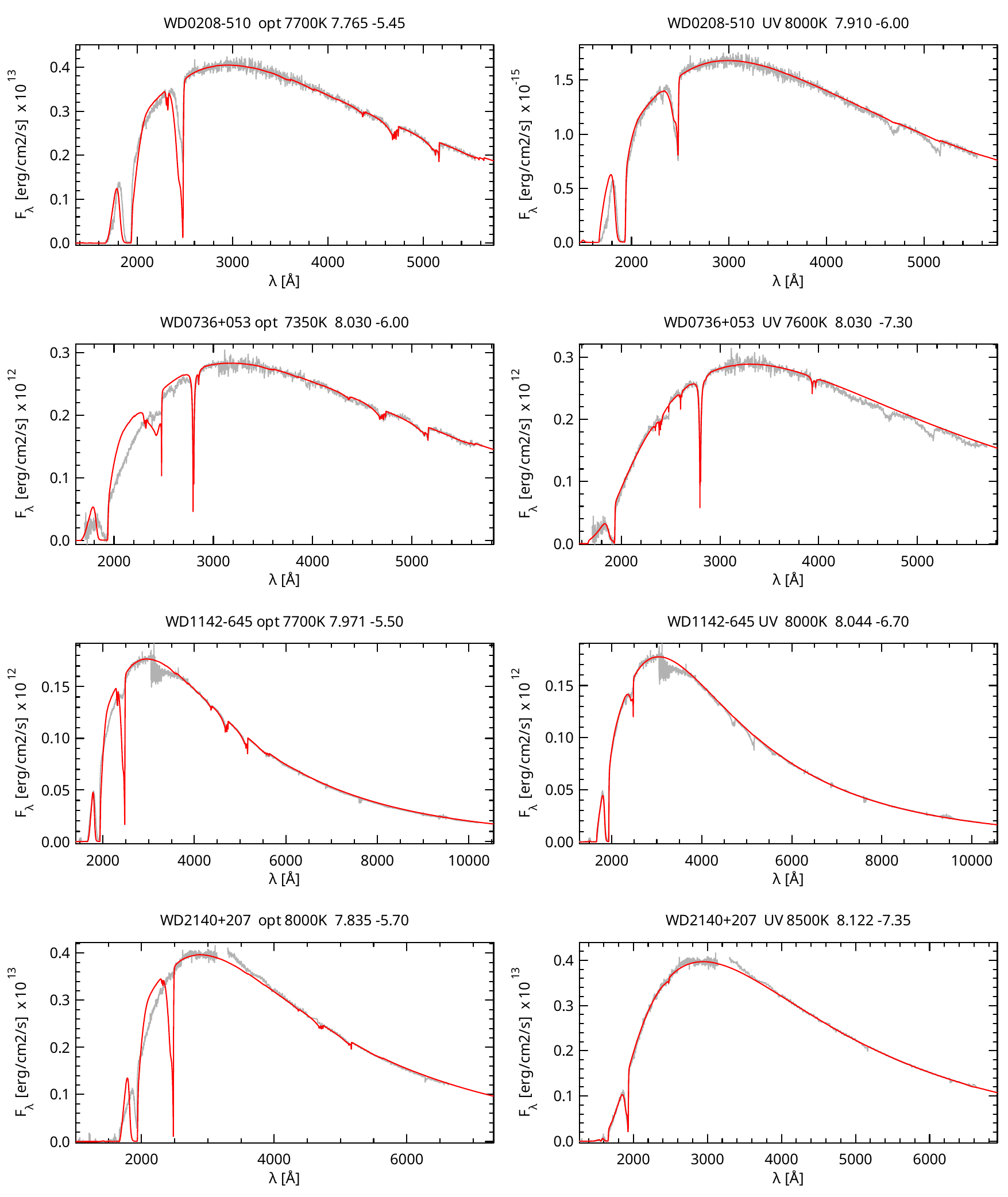}
\caption{Comparison of fits with the carbon abundance from
optical bands (left) or UV lines (right). The numbers at the
top of the panels are \Teff, \logg, and [C/He].
 \label{Fig2_DQ}}
\end{figure*}

\begin{figure}[ht!]
  \centering \includegraphics[width=0.49\textwidth]{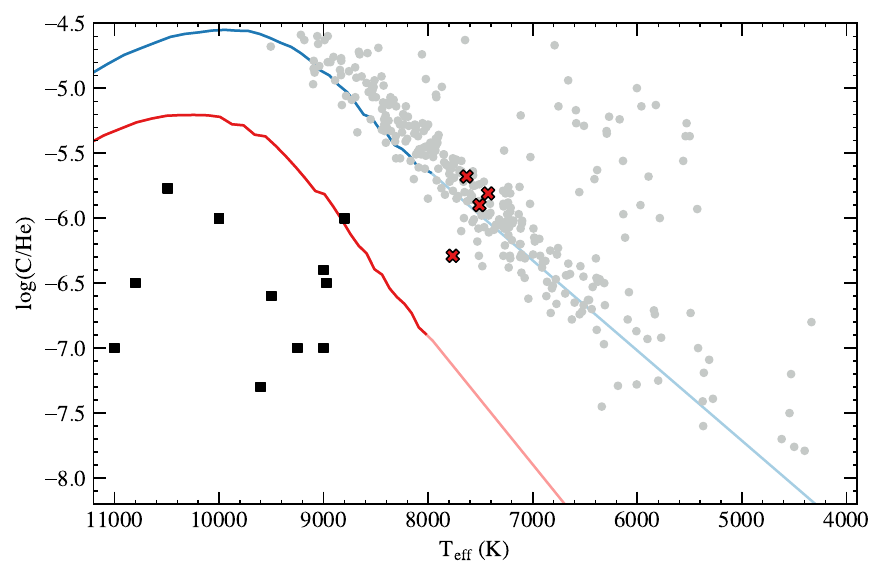}
  {\caption{Carbon abundances as function of \Teff, adapted from
      Fig.~12 in \citet{OBrien.Tremblay.ea2026}. The gray background
      sources are abundances determined from the optical Swan bands
      \citep{Blouin.Dufour2019,Coutu.Dufour.ea2019,Tremblay.Hollands.ea2020,
        OBrien.Tremblay.ea2023,OBrien.Tremblay.ea2024}. The red
      crosses are the four objects from \citet{OBrien.Tremblay.ea2026}
      discussed in this work. The black squares are literature values
      determined from the UV atomic lines listed in
      \citet{Weidemann.Koester1995}. Three of these objects originally
      seemed to follow the gray sequence. They were reanalyzed for
      this work with the new unified line profiles, resulting in much
      lower carbon abundances. The continuous lines show the predicted
      sequences of carbon pollution for 0.55 (blue) and
      0.60\,M$_\odot$ (red) from \citet{Bedard.Bergeron.ea2022}.}
\label{Fig3_DQ}}
\end{figure}

Fig.~\ref{Fig1_DQ} shows a (rather noisy) IUE spectrum of WD0806$-$661
(L97-3). This was the first far-UV spectrum of a white dwarf
classified as DC (without features in the optical range) that showed
strong lines of neutral carbon, and it is still one of the best
available spectra. Recent optical spectra with a high S/N also show
very tiny Swan bands (Jay Farihi, priv.com). The model is not a final
fit, but a demonstration that the spectral lines, including the
unified profiles, provide a reasonable fit to the strong lines. If the
transition probability for the 1930\AA\ line were significantly
incorrect, for instance, the other lines would also have large
errors. This is highly unlikely.

The C$_2$ Swan bands in our models were calculated using the so-called
just overlapping line approximation (JOLA)
\citep{Zeidler-KT.Koester1982}. \cite{Coutu.Dufour.ea2019} claimed
that this produces a significantly different absorption from their
line-by-line calculations. In discussions with P. Dufour, we have
shown that this is not the case with our code. We repeated this
comparison with the C$_2$ line data from the \mbox{ExoMol} database
\citep{Yurchenko.Szabo.ea2018} and our JOLA method with the same
result. We also again verified our calculations of the partition
function for the C$_2$ molecule and the dissociation energy. Our
partition function based on \cite{Irwin1981} agrees to within a few
percent with the data from the ExoMol database. The dissociation
energy we used is confirmed by the recent calculations of
\citet{Visser.Beck.ea2019}. No obvious problems for the UV lines or
the optical Swan bands were found. The question then is why they lead
to such discrepant abundances.

\section{Demonstration of the problem}
We used the procedure to compare UV with optical results, resulting in
two separate sets of \Teff, \logg\, and [C/He] for each star. In a
first step, we determined the carbon abundance from the optical Swan
bands.
\begin{enumerate}
\item We used the shape of the UV flux distribution to estimate
  \Teff. Varying this within the range acceptable for the UV, we tried
  to fit also the optical flux distribution as well as possible.
\item We then fitted the optical Swan bands to get a carbon abundance
  [C/He].
\item We then obtained the radius from the observed flux, the model
  flux, and the Gaia distance.
\item From the radius and the mass-radius relation we determined the
  surface gravity \logg.
\item We iterated the above steps until convergence was achieved.
\end{enumerate}

Next, we repeated the above procedure, but fit the UV lines to measure
the carbon abundance. Because the C abundance is lower, the atmospheric
parameters also change, usually toward higher \Teff\ and \logg. An
exception is WD0736$+$053, where we used the dynamical mass
\citep{Bond.Gilliland.ea2015} to obtain a fixed \logg\ of 8.03.

We did not use a formal $\chi^2$ fitting. The interplay between \Teff,
\logg, the carbon abundance, and sometimes hydrogen abundance is
complex. A $\chi^2$ procedure can easily be incorrect, especially when
the models have systematic errors, which likely is the case here. We
instead changed one parameter at a time, using the range of the
observed spectrum that was most sensitive to that parameter, and
iterated over all parameters until the fit was deemed satisfactory.
As found also by \citet{OBrien.Tremblay.ea2026}, a weak trace of
hydrogen can in some cases improve the fit to the UV spectrum through
the red wing of Lyman $\alpha$, broadened by helium.  However, because
of unsatisfactory fits, this cannot be taken as a reliable abundance
determination. WD0736$+$053 is one of the rare DQ showing metals other
than C. The strongest lines are the \ion{Mg}{ii}\,2796 and 2804\,\AA,
the \ion{Ca}{ii}\,3935 and 3970\,\AA\ resonance lines, and a number of
\ion{Fe}{i} and \ion{Fe}{ii} lines near 2400\,\AA. We therefore
included [Mg/He] = -10.90, [Ca/He] = -12.00, and [Fe/He] = -11.00 in
the model. The abbreviated notation is used here for the logarithmic
number abundance ratios.

Fig.~\ref{Fig2_DQ} compares the best fits for the two methods for all
four objects. The first fit method (optical) always resulted in a
good fit to the optical Swan bands and the optical relative flux
distribution. However, with this carbon abundance, the fit is
completely unsatisfactory for the UV region because the predicted
lines are much too strong, and the shape of the spectrum is not well
reproduced.

On the other hand, with the carbon abundances from the UV line fits,
the predicted shape of the SED agrees quite well with the
observations, usually also in the optical range, though at different
\Teff\ from the optical fit. This occurs because the shape of the SED
changes significantly with the lower carbon abundance and higher
\Teff, fitting the optical spectrum as well as for the other (optical)
solution.  However, the Swan bands are not reproduced at all and are
predicted to be far too weak.

A different look at the problem is shown in Fig.~\ref{Fig3_DQ},
adapted from Fig.~12 in \citet{OBrien.Tremblay.ea2026}. The figure
shows the well-defined sequence for cool DQs, as determined from the
optical Swan bands \citep{Dufour.Bergeron.ea2005,
  Koester.Knist2006}. However, the objects with carbon abundances
determined from the UV spectral lines are found to lie substantially below
this sequence.
\begin{figure}[ht!]
  \centering
  \includegraphics[width=0.49\textwidth]{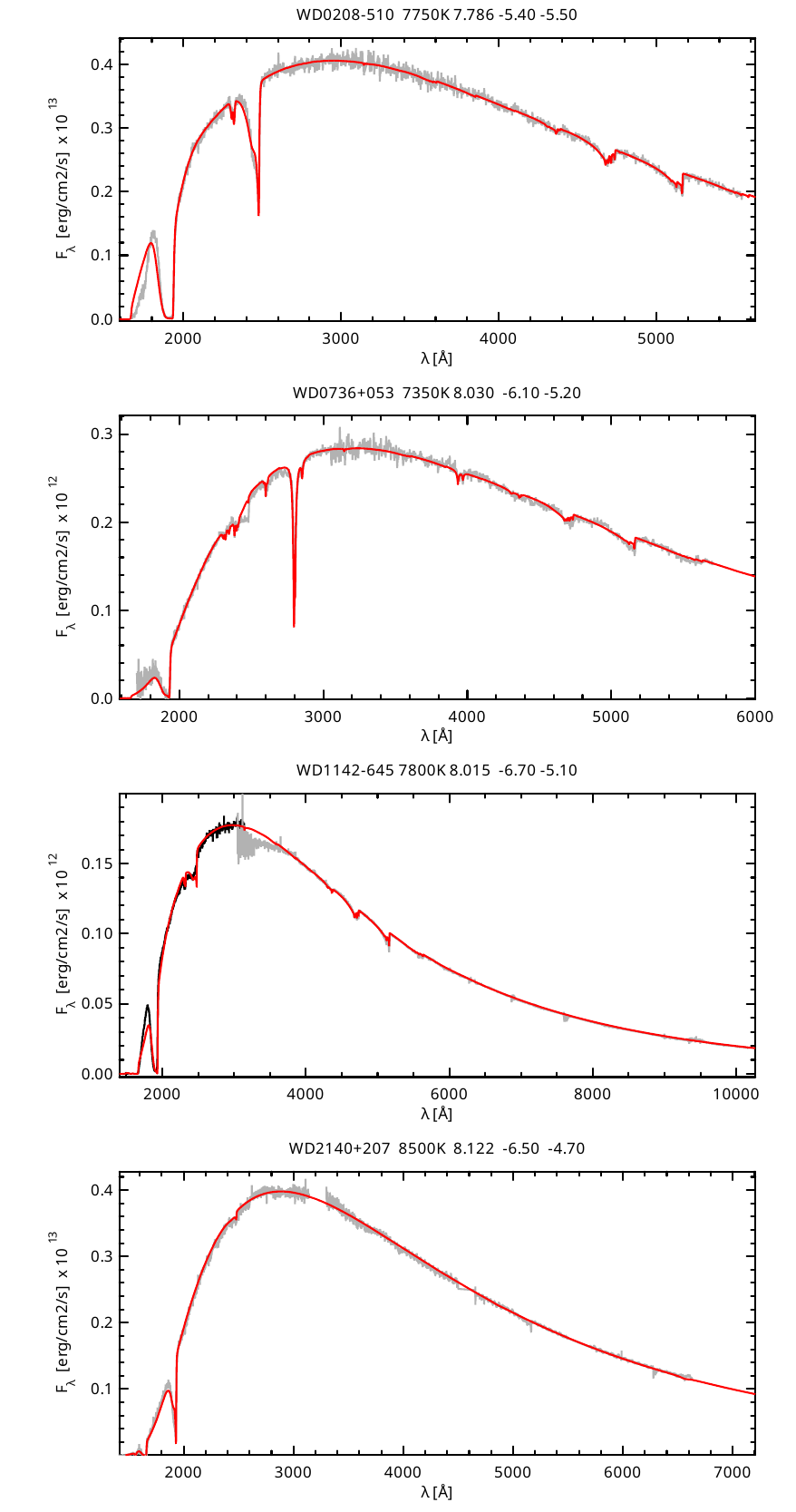}
  \caption{Fitting the complete spectra of the four DQ with
    inhomogeneous models. The numbers at the top of each panel show the
    effective temperature, \logg, [C/He], and [H/He].
 \label{Fig4_DQ}}
\end{figure}

\begin{figure}[ht!]
  \centering
  \includegraphics[width=0.49\textwidth]{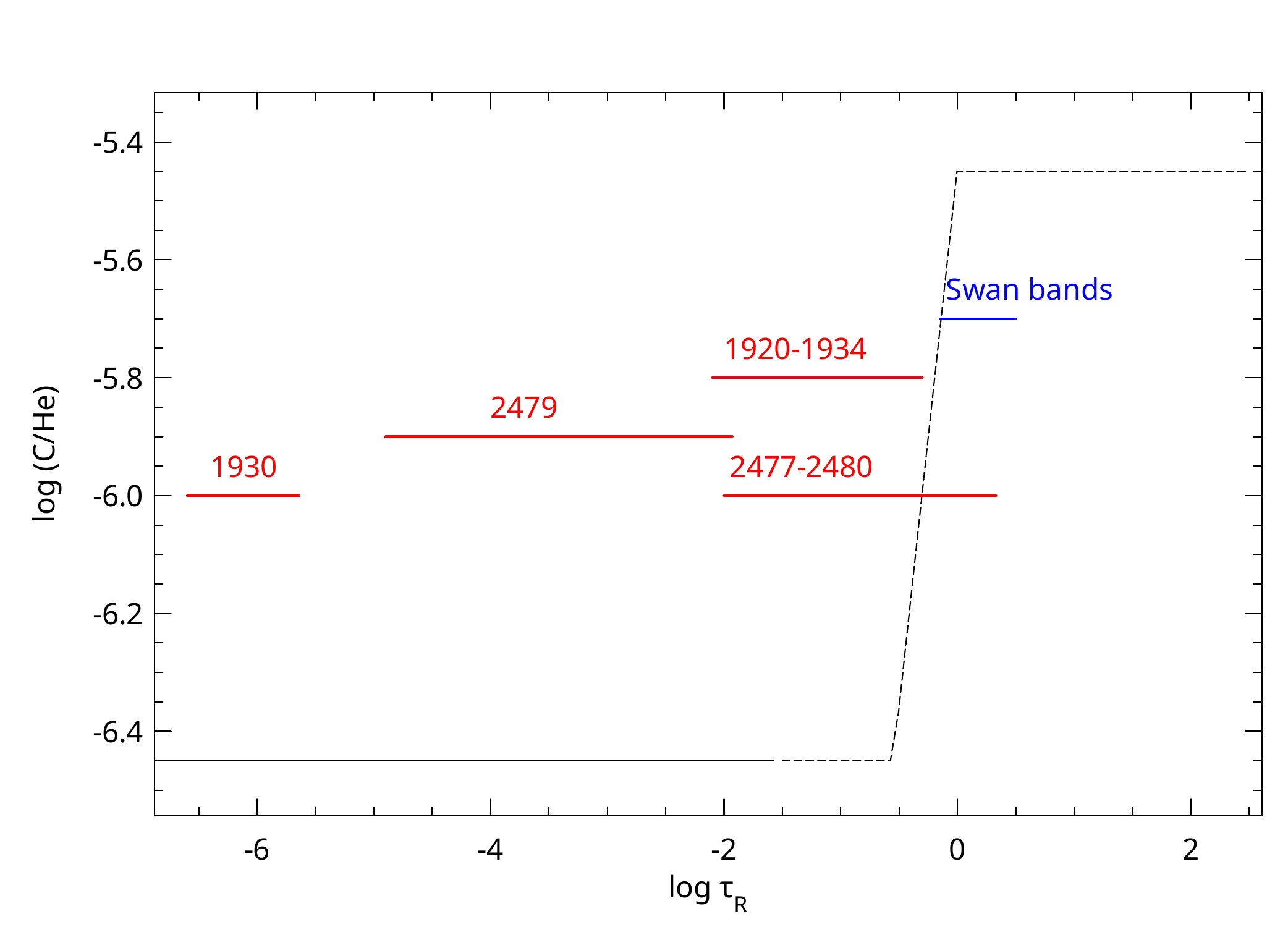}
\caption{Stratified carbon abundance in WD0208$-$510. The horizontal bars
  show the regions in which the line core (one number) or a wider
  interval around the core are formed. In the latter case, the two
    numbers define the points where the monochromatic optical depth is
    two-thirds. The dashed line shows the convective region as predicted by the
  MLT version we used, and the continuous line at lower optical depths shows
  the radiative region.  The apparently linear decline in the
  transition zone is caused by the log -- log presentation. This is an
  exponential decline in the carbon abundance with geometrical height.
 \label{Fig5_DQ}}
\end{figure}

\section{A possible solution}
When the fits to the UV and the optical bands disagree with the
parameters, in particular the carbon abundance, but no problems are
found in both cases, the atmosphere models are left as the only
plausible problem. Possible uncertainties are 1) the description of
the convection zone with the mixing-length approximation (MLT). Our
models currently use version 2 \citep{Fontaine.Villeneuve.ea1981},
with a mixing-length parameter (mixing length divided by pressure
scale height) $\alpha = 0.8$. We tested other values, but the effect
on the convection zone is negligible because the stratification is
practically adiabatic. 2) An unknown opacity source in the UV
is another possible uncertainty. This was proposed previously
\citep{Dufour2011,Coutu.Dufour.ea2019}, and while it is not possible
to exclude this definitively, we know of no evidence. 3) The only
remaining option is an inhomogeneous abundance structure of the trace
element carbon. The top layers of white dwarf atmospheres are always
radiative because the temperature gradient is flat and the convective
energy transport becomes inefficient at low densities.  In our models,
the transition between convection and radiative layers with our choice
of the MLT version is approximately at a Rosseland optical depth of
$\tau = 0.05 - 0.10$ for the objects we considered. While the
convection zone will be completely mixed, this is not necessarily the
case for the region above it. Carbon atoms will tend to diffuse
downward, while possible overshoot on top of the convection zone might
push them upward.

We consider the third option the most probable solution. When we
artificially set the carbon abundance in the radiative layers of
WD0208$-$510 at $1/10$, the value determined from the optical Swan
bands showed the desired effect: the UV lines became much weaker, but
the Swan bands remained unchanged, although the fit was not
perfect. For a more realistic distribution, we took diffusion
processes of C relative to the He background into account. The
diffusion (or gravitational settling) that is usually considered in
white dwarfs requires the existence of an electric field, caused by
the tiny shift between electrons and ions in a gravitational
field. Therefore, the background and diffusing ion have to be charged
particles. In the optically thin region above the convection zone in
these cool DQ, the matter is completely neutral, and the diffusion
occurs between neutral gases. Adapting eq.(2.3) from
\citet{Montmerle.Michaud1976} for the case of neutral matter, we write
the equation for the carbon diffusion velocity $v_C$ as trace element
in background He as
\begin{equation}
    v_C = D \left[ -\frac{\partial \varepsilon_C}{\partial r}
      -\frac{(m_C - m_{He}) \, g}{kT} \right],
\end{equation}
with the diffusion coefficient $D$, $\varepsilon_C$ the carbon abundance,
$r$ the radius variable, $k$ the Boltzmann constant, $T$ the
temperature, $m$ the atomic masses of carbon and helium, and $g$ the
gravitational acceleration. When $T$ and $g$ are constant, this
can be integrated for the equilibrium condition $v_C = 0$,
\begin{equation}
  \varepsilon_C  =  \varepsilon_C(r_0)\,
      \exp\left[{-\frac{(m_C-m_{He})\,g\, (r-r_0)}{kT}}\right],
\end{equation}
with $r_0$ a reference point at the top of the mixing zone.  This
result is very similar to the barometric altitude equation governing
the change in the $O_2/N_2$ ratio with height in the terrestrial
atmosphere.  The very steep decline in the carbon abundance would lead
to very low values in the optically thin region and does not produce
any carbon lines. We therefore limited the decrease at $1/10$ of the
optical abundance. While this is an arbitrary choice, motivated
empirically by the simplicity and the final result, we tested another
case in which the steep decline led over into a much softer
exponential decline. When we adjusted the parameters such that the
abundance at $\tau_R = 0.1$ was still $\approx 1/10$ of the nominal
abundance in the convection zone, the two spectra were practically
identical, with only a tiny difference in the center of the
2479\,\AA\ line.  In the future, a physically more plausible
justification for a similar distribution can hopefully be found.
\begin{table}
      \caption[]{Parameters for the inhomogeneous models}
         \label{inhom}
         \centering
\tabcolsep=4.0pt        
\begin{tabular}{l r r r r r}        
\hline\hline                 
object&\Teff[K]&\logg&M/\Msun&[C/He]&[H/He]\\   
\hline                      
WD0208$-$510& 7750& 7.786 &0.457&-5.40&-5.50\\   
WD0736$+$053& 7350& 8.030 &0.594&-6.10&-5.20 \\
WD1142$-$645& 7800& 8.015 &0.585&-6.70&-5.10\\
WD2140$+$207& 8500& 8.122 &0.653&-6.50&-4.70\\
\hline                                 
\end{tabular}
\tablefoot{The carbon abundances are those in the convection
  zone.  Additional metals in WD0736$+$053 are [Mg/He] = -10.7,
  [Ca/He] = \goodbreak -12.0, and [Fe/He] = -11.0}
\end{table}
 
With these assumptions, it is possible to obtain a good fit for the
overall energy distribution, the optical Swan bands, and for the UV
atomic lines in all four objects, as shown in Fig.~\ref{Fig4_DQ}. The
parameters are collected in Table\,\ref{inhom}. In all objects, weak
traces of hydrogen significantly improve the fit, but they might be
just an indication of deficiencies in the models, for instance,
details of the stratification.

We emphasize that the aim of this study is to suggest a solution for
the discrepancy between carbon abundances determined from the UV
atomic lines versus those from the C$_2$ Swan bands. It is not a full
analysis: we have neglected available observations such as the optical
photometry. We did not study the discrepancies between our
result for the mass of WD0208$-$510 and the higher values obtained by
\cite{Zeng.Brandt.ea2022} and \cite{Huang.Ji.ea2025}, for example, which are
probably caused by the very bright star within 2\arcsec. We
therefore did not add parameter errors, and the data in Table\ref{inhom}
should only be used with great care.

\section{Discussion}
Figure~\ref{Fig5_DQ} indicates why the proposed scenario works
empirically.  The UV lines are mostly formed in the outer radiative
region, as opposed to the much weaker Swan bands, which are formed
closer to the continuum layers. The nominal top of the convection zone
is not suited as the reference point for the change in the carbon
abundance; it has to be near the optical depth 1. This is an empirical
result, driven by the attempt to fit the UV lines and Swan
bands. Another indication is the strange shape of the 2479\AA\ line in
several objects, which might be explained by the line-forming region
falling right on the transition.

Taken at face value, this transition would be still inside the
convection zone, in contradiction with simulations showing that within
the convection zone and including a region of overshoot, the matter
should be thoroughly mixed \citep{Cunningham.Tremblay.ea2019}.

The difference of a factor of 10-20 in optical depth seems large, but
we note that this corresponds to only $\approx0.5$ pressure scale
heights. It is well known that the mixing-length approximation is a
crude description of convection. A comparison of the results for
helium-rich models between 1D model atmospheres with 3D
radiation-hydrodynamic simulations was presented by
\citet{Cukanovaite.Tremblay.ea2018}. While the numerical data for the
top of the convection zone as defined by the Schwarzschild criterion
have not been published, they are available to us: at \Teff\ =
14000\,K, the (log) optical depth of the top is $-1.609$ for the
1D versus $-0.502$ for 3D. At \Teff\ = 10000\,K, the difference is
$-2.223$ versus $-0.463$. While the convection zones in hydrogen-rich
DA change substantially in this \Teff\ interval, the change is much
smoother in helium-rich models. This suggests that the result for the
range of our DQ of $\approx 8000$\,K might not be too different from
the 10000\,K values, that is, a 1.76\,dex difference between the top
unstable layers in 1D versus 3D models.
 
Calculations of overshoot such as those by
\cite{Tremblay.Ludwig.ea2015}, \cite{Cunningham.Tremblay.ea2019}, and
\cite{Kupka.Zaussinger.ea2018}, have always concentrated on the
overshoot at the bottom of the convection zone. This is very important
for the determination of the mixed mass, the accretion fluxes of
metals in DZ, or the thickness of the He layer in DQ white dwarfs
\citep{Bedard2024,Koester.Kepler.ea2020}.  However, our results apply
to the upper convective boundary, where more work is needed to
understand convective mixing properties. We also note that these are
all model calculations; there is no observational proof that the
convection reaches up to $\tau_R = 0.1$ instead of 1.0.

  \section{Conclusions}
The only demonstrated possible solution for the discrepancy between UV
and optical fitting is an inhomogeneous abundance structure of carbon,
with lower abundance in the upper layers than in the
convection zone. How this is possible in the presence of convection in deeper
layers is not yet understood and needs further study.  In the
following, we assume that a physical reason for the stratification, its
shape, and maintenance can be found, and we discuss some consequences.

The homogeneous models with C abundance from the UV and the
inhomogeneous models generally lead to higher \Teff, and thus, via the
Gaia parallax and the radius, to higher \logg\ and masses.
The reason is that the lower opacity in the UV, which mostly stems
from the carbon lines, flattens the model slope in the 2000 --
3000\,\AA\ region and enforces higher \Teff\ in the model. This is an
interesting effect because the optical studies of
\cite{Coutu.Dufour.ea2019} and \cite{Koester.Kepler2019} reported that
the average masses of the DQ are approximately $0.05$\,M$_\odot$ lower
than those of the other helium-rich types DB and DC. If this were
confirmed for a much larger sample of DQ, it would demonstrate that
the low masses are a failure of the homogeneous model atmospheres and
are not real.  Vice versa, higher opacities in the UV would lead to
even lower masses, which makes the assumption of an unknown UV opacity
less likely.

That all object fits are improved by adding similar weak
traces of hydrogen raises the question whether this is real or
indicates a deficiency of the models. While the detection of H$\alpha$
in WD0736$+$053 is reassuring, independent direct confirmations of
hydrogen in more objects are needed before this can be used to infer
hydrogen abundances in the DQ.

In our scenario, the abundance of carbon determined from the optical
Swan bands correctly describes the convection zone.  This is important
because this value is used in envelope calculations aimed at
determining the thickness of the helium layer, for instance
\cite{Koester.Kepler.ea2020} and \cite{Bedard2024}. There will
therefore be no dramatic changes in our understanding of the structure
and evolution of DQ white dwarfs. If we wish to interpret UV spectra,
we would obtain lower abundances, but we would know that this is not a
failure of atomic data or any fundamental problem of the models.

\begin{acknowledgements}
This project has received funding from the European Research Council
(ERC) under the European Union’s Horizon 2020 research and innovation
programme (grant agreement no. 101020057).
\end{acknowledgements}

\end{document}